\documentclass[%
aip,
 amsmath,amssymb,
 reprint,%
]{revtex4-1}

\usepackage{graphicx}%
\usepackage{dcolumn}%
\usepackage{bm}%

\usepackage[utf8]{inputenc}
\usepackage[T1]{fontenc}
\usepackage{mathptmx}
\usepackage{etoolbox}
\usepackage{color}
\usepackage[percent]{overpic}
\definecolor{green2}{RGB}{0,115,4}
\usepackage{chemformula}
\usepackage[version=4]{mhchem}
\usepackage{xr}
\makeatletter
\def\@email#1#2{%
 \endgroup
 \patchcmd{\titleblock@produce}
  {\frontmatter@RRAPformat}
  {\frontmatter@RRAPformat{\produce@RRAP{*#1\href{mailto:#2}{#2}}}\frontmatter@RRAPformat}
  {}{}
}%
\makeatother
\begin{document}

\title[]{Active motion and stability of
a cluster of antiparallel spinners}
\author{Andr\'{e}s C\'{o}rdoba}
\email{acordobau@eafit.edu.co}
\affiliation{Área de Ciencias Fundamentales,
Escuela de Ciencias Aplicadas e Ingeniería, Universidad EAFIT, Medellín 050022, Colombia}
\author{Thomas Martinod}
\affiliation{Área de Ciencias Fundamentales,
Escuela de Ciencias Aplicadas e Ingeniería, Universidad EAFIT, Medellín 050022, Colombia}
\author{Jay D. Schieber}
\affiliation{Pritzker School
of Molecular Engineering, University of Chicago,
Chicago, Illinois 60637, United States}

\date{\today}%

\begin{abstract}
A cluster of pairs of antiparallel spinners in the Stokes flow regime is studied by using a mean-field approach to calculate the effect of hydrodynamic interactions between the pairs. It is shown that in those clusters a net translational or swimming motion arises from the hydrodynamic interactions alone. The magnitude of the swimming velocity increases with increasing volume fraction of pairs of spinners. Additionally the clusters are only stable under certain crystalline arrangements. By symmetry, the hydrodynamic torques that orient the pairs vanish identically in clusters arranged in a simple cubic lattice when the two spinners of each pair are in contact, which are therefore neutrally stable, while they are reinforced in hexagonal lattices. Clusters arranged in a three-dimensional hexagonal lattice are stable and produce the largest translational velocities among the stable arrangements. Monolayer clusters organized in a hexagonal lattice are also stable but have a lower translational velocity. Clusters organized in a three-dimensional body-centered cubic lattice are also stable, over the same range of orientations as the hexagonal ones and with larger stabilizing torques. The results are in good qualitative agreement with more detailed simulations of monolayer clusters. Moreover, the approach employed here provides a coarse-grained
tool to identify possible crystalline arrangements that clusters of antiparallel spinners (or other types of swimmers) may form. Some of those configurations may be difficult to observe in more detailed simulations, but the method presented here can provide a fair estimate of the conditions under which they form.

\par\medskip
\noindent\textit{The following article has been submitted to Physics of Fluids.}
\end{abstract}

\maketitle

\section{Introduction}

Microswimmers and nanomotors can in general be described as
micrometer- or nanometer-sized objects that have an intrinsic
mechanism to convert local chemical energy into propulsive forces.
Microswimmers are able to overcome thermal forces and drag
from the surrounding fluid medium
to move at a constant velocity through their environments
\cite{OyamaJPSJ2017, gomez2017tuning, LugliJPCC2012}.
This allows microswimmers to perform mass transport
at rates faster than by simple diffusion alone.

Microswimmers are widely found in nature,
but in recent years micro and nano fabrication techniques have also
allowed the design and construction of synthetic microswimmers.
A widely studied type of artificial microswimmers are Janus
particles, which have an inert half and
a catalytic half. Depending on the swimming mechanism both biological and
synthetic microswimmers can be broadly classified into two main types,
\textit{pushers} and \textit{pullers}. When the swimming force
is generated in the rear or ``the tail'' of the microswimmer they are called
pushers. The flow field around pushers resembles an
extensile dipole, since the swimmer pushes fluid back on its
tail and drags fluid along on its head. Bacteria such as \textit{Escherichia coli}
and Janus microparticles with a hemisphere of a platinum catalyst
\cite{EbbensLangmuir2011} have been observed to be pushers. When
the swimming force is generated in the front or ``the head'' of the microswimmer
they are called pullers. The flow field around a puller resembles a contractile dipole
since the tail drags fluid along and the head pulls fluid back. In nature
microorganisms with anterior flagella like the
\textit{Chlamydomonas} algae are puller-type swimmers.
The experimental reports of synthetic puller-type
microswimmers are more scarce. Recently it has been
shown experimentally that Cu-coated \ce{SiO2}
particles undergo a cap-forward motion when suspended
in a \ce{H2O2} solution while maintaining their Janus orientation
parallel to the direction of motion \cite{sharan2022upstream}.
These Cu-coated particles swim upstream under an
externally imposed flow which has been shown to be a characteristic of
puller-type microswimmers \cite{sharan2022upstream,
cordoba2025stable}.

Although Brownian forces can introduce some degree of rotational motion
in the aforementioned microswimmers the
swimming mechanism produces fairly straight trajectories for both
pushers and pullers \cite{cordoba2020simple}.
However, other types of active motion due to self-generated
torques have also been observed in nature
\cite{ishikawa2020stability,tan2022odd,wang2013rotational,
brandstatter2023curvature,vagne2025generic}.
Likewise, efforts to produce synthetic active particles
have yielded nanomotors with rotational degrees of freedom
\cite{liu2010light, valadares2010catalytic}.
Recently, it has been shown that grafting clusters
of enzymatic motors onto a rigid structure such as a lipid vesicle
enables the engineering of self-driven microscale spinners
with independent axes of rotation \cite{valadares2010catalytic}.

Generally, in moderately concentrated
suspensions, microswimmers exhibit complex collective behavior
including swarming and self-assembly \cite{krishnamurthy2015collective,
wu2000particle,sokolov2007concentration, dunkel2013fluid,wu2006collective}.
While individual microswimmers may obey simple rules, when assembled into groups
in a highly ordered way, they exhibit complex and intriguing
swarming behavior \cite{chen2024enzymatic,wang2020coordinated}.
In the case of micro- and nano-motors with rotational degrees of freedom
a full understanding of how complexity emerges from motility
must incorporate the effects of rotational dynamics.
Assemblies of self-rotating particles are gaining interest as a novel realization of active
matter with unique collective behaviors such as edge currents and non-trivial dynamic states.
For example, certain biological systems exhibit rotational motion, including ``dancing''
Volvox colonies \cite{ishikawa2020stability}, \textit{Patiria miniata} starfish embryos
that rotate while forming orientationally ordered ``living chiral
crystals'' \cite{tan2022odd}, and even aggregates of certain human cells
\cite{wang2013rotational,brandstatter2023curvature,vagne2025generic}.
Moreover, coordinated rotational movement has been
observed during normal 3D morphogenesis that regulates laminin matrix assembly
but is lost in cancer-derived epithelial cells \cite{wang2013rotational}.

Prior works have demonstrated hydrodynamically driven collective
behavior in spinner systems by focusing on the Stokes regime
\cite{yeo2015collective, matsunaga2020diffusion},
two dimensions \cite{hrishikesh2022phase,goto2015purely},
or externally driven particles with aligned torques
\cite{goto2015purely,shen2020two,shen2023collective}.
Recently \citet{pingali2025orientational} investigated
self-driven inertial spinners capable of 3D reorientation, and
thus of far richer collective behavior than externally driven
systems. More specifically, that work considered
a monolayer of spheres with intrinsic torque
(and no other self-propulsion), aiming to provide insights
into motile systems that exhibit rotation. The systems were studied
using molecular dynamics simulations coupled with fully resolved
three-dimensional (3D) hydrodynamics. More specifically,
they used the smoothed profile
method \cite{nakayama2005simulation,molina2013hydrodynamic} to
explicitly solve for the incompressible fluid flow
around spinners in 3D through direct numerical simulation of hydrodynamics.
Notably, that work demonstrated that
the flows generated by rotational motion alone suffice to
induce translation, collective behavior, and spatial and orientational
order in these spinner systems.

In this paper we consider a cluster of pairs of antiparallel spinners in the
Stokes flow regime.
We study these pairs of antiparallel spinners because they
have been previously shown to produce a net translational velocity
and produce stable crystalline monolayer clusters \cite{pingali2025orientational,
yeo2015collective}. But unlike previous work, we employ a
mean-field level of description to describe the cluster
and, in addition to monolayers, we also study 3D clusters.
As usual with coarse graining, our motivation to develop
a mean-field description of these spinner clusters is twofold.
First, to gain deeper insights into the physics that underlies
this interesting phenomenon allowing the development of intuition for molecular engineering
\cite{schieber2020multiscale}.
Second, to make predictions of systems larger than what is possible with more detailed
models. In a successful coarse graining, variables should only retain the
necessary physics for the problem of interest \cite{schieber2020multiscale}.
An overly detailed model can become
cumbersome and have too many adjustable parameters.
The mathematical model developed here is described in Section \ref{modeling}.
The predictions of the model are discussed in Section \ref{results_discussion},
where we show that in clusters of antiparallel spinners a net translational
or swimming motion arises from the hydrodynamic
interactions alone. Moreover we study the stability of the cluster around
different crystalline arrangements,
considering both monolayers (\textit{i.e.} 2D arrangements) and fully 3D arrangements.
We show that the magnitude of the swimming velocity in the
cluster increases with increasing concentration of pairs of antiparallel spinners.
Moreover the clusters are only stable under certain crystalline arrangements.
It is shown that the stability of a particular crystalline arrangement
arises from the magnitude and direction of the hydrodynamic torques.
Finally, we use a symmetry argument to explain why these torques vanish
identically in the simple cubic arrangement when the two spinners of each pair are in contact, which is therefore neutrally stable,
and are reinforced in the hexagonal arrangement.

\section{Mathematical Modeling}\label{modeling}

\begin{figure}[h t]
\centering
\includegraphics[width=\linewidth]{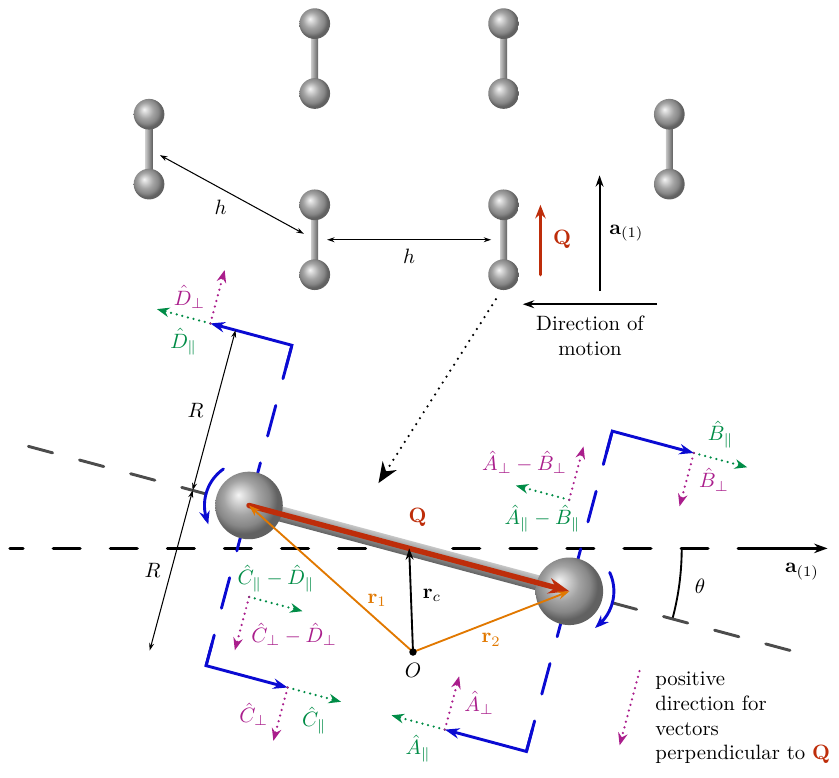}
\caption{Top: a unit cell of a cluster of
antiparallel spinner
pairs organized in a hexagonal crystalline arrangement.
Bottom: a close-up of one of the pairs of antiparallel
spinners. Here $\bm{Q}$ is shown slightly misaligned with $\bm{a}^{(1)}$
in order to define the angle $\theta$ between them, which is positive in the
counterclockwise direction and negative in the clockwise direction (the misalignment drawn here corresponds to $\theta<0$).
Both panels are drawn in the plane perpendicular to the unit vector
$\hat{\bm{n}}$, which is parallel to the axes of rotation of
the spinners and points out of the page.
The unmarked one-sided solid blue arrows represent the point forces that make each
spinner rotate and the direction in which they act.
The dotted arrows represent the fluid velocities that are induced by the
hydrodynamic interactions with the other pairs of spinners in the array. The
direction of the velocities shown in this figure represents a case where the hydrodynamic
interactions will push $\bm{Q}$ towards its initial orientation, stabilizing the cluster.}
\label{fig1}
\end{figure}

\begin{figure*}[h t]
\centering
\includegraphics[width=0.475\linewidth]{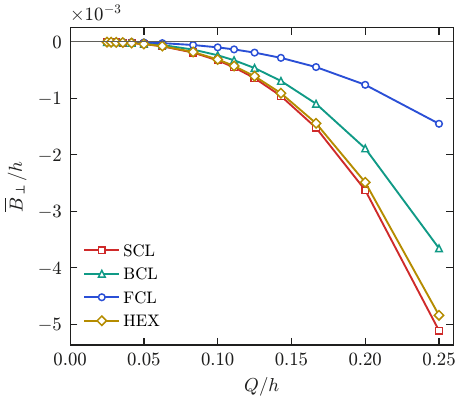}~~~~~
\includegraphics[width=0.425\linewidth]{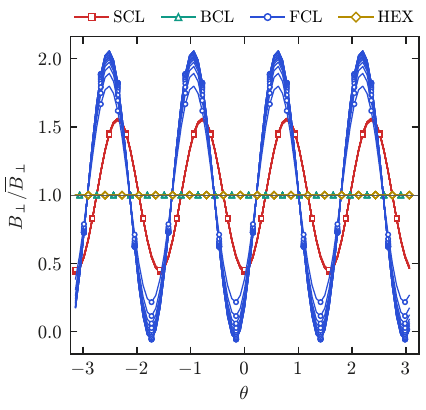}
\caption{Center of mass velocities for antiparallel pairs of spinners in
clusters with different 3D crystalline arrangements. The left panel shows the
velocity averaged over different orientations with respect to one of the basis vectors
of the crystalline lattice. The right panel shows how the center
of mass velocity depends on the orientation with respect to one of the basis vectors
of the crystalline lattice, \textit{i.e.} $\bm{a}^{(1)}$.
The angle $\theta$ is positive when the pair of spinners
rotates in a counterclockwise direction and negative when clockwise.}
\label{fig2}
\end{figure*}

The antiparallel pair of spinners are modeled using four point forces.
The pair of spinners rotates in a plane that is perpendicular to the
unit vector $\hat{\bm{n}}$. The position of the center of the spinner that rotates in the
counterclockwise direction, as seen from the tip of $\hat{\bm{n}}$, is $\bm{r}_1$ and the position
of the spinner that rotates in the clockwise direction
is $\bm{r}_2$. The vector connecting the centers of the two
antiparallel spinners is
$\bm{Q}:=\bm{r}_{2}-\bm{r}_{1}$, and the
center of mass of the pair of rotating spinners is $\bm{r}_c:=(\bm{r}_1+\bm{r}_2)/2$.
Starting from $\bm{r}_1$ and in a direction perpendicular to $\bm{Q}$ and $\hat{\bm{n}}$
we locate point forces at a distance $R$ and $-R$. Since this is the
counterclockwise spinner
the point force located at $R$ starting from $\bm{r}_1$ has a negative sign while
the point force at a distance of $-R$ starting from $\bm{r}_1$ has a positive sign.
Similarly, starting from $\bm{r}_2$ and in a direction perpendicular to $\bm{Q}$ and
$\hat{\bm{n}}$ we locate point forces at a distance $R$ and $-R$.
This latter one is the clockwise spinner therefore the point
force located at $R$ starting from $\bm{r}_2$ has a positive sign while
the point force at a distance of $-R$ starting from $\bm{r}_2$ has a negative sign.
Note then that $R$ can be interpreted as the radius of each individual spinner.
A diagram of the model we use to describe the pair of antiparallel spinners
is shown in Figure \ref{fig1}.
Mathematically the force density that the fluid exerts on a single pair of antiparallel spinners
can be written as,
\begin{align}\label{fconf}
\bm{F}(\bm{r},\bm{r}_c,\bm{Q})=\zeta
 V^{\rm S}\bigg\{&\delta\left(\bm{r}-\left[\bm{r}_c+\frac{\bm{Q}}{2}+
 \frac{R}{Q}\bm{Q}\times\hat{\bm{n}}\right]\right) \\ \nonumber
&-\delta\left(\bm{r}-\left[\bm{r}_c+\frac{\bm{Q}}{2}-
 \frac{R}{Q}\bm{Q}\times\hat{\bm{n}}\right]\right) \\ \nonumber
&-\delta\left(\bm{r}-\left[\bm{r}_c-\frac{\bm{Q}}{2}+
 \frac{R}{Q}\bm{Q}\times\hat{\bm{n}}\right]\right) \\ \nonumber
&+\delta\left(\bm{r}-\left[\bm{r}_c-\frac{\bm{Q}}{2}-
 \frac{R}{Q}\bm{Q}\times\hat{\bm{n}}\right]\right) \bigg\} \frac{\bm{Q}}{Q},
\end{align}
where $\delta(...)$
is the Dirac delta function, $\zeta$ is a friction coefficient, $V^{\rm S}$
is the velocity at which each individual spinner rotates. Note then that
$\zeta V^{\rm S}$ is the magnitude of each point force, so that $2R\zeta V^{\rm S}$ is the magnitude of the self-generated torque
that makes each spinner rotate.
At sufficiently low Reynolds numbers
the velocity field generated by an array of such pairs of spinners can be calculated using
the Stokes equation and the mass balance for an incompressible solvent
\cite{hasimoto1959periodic, sangani1982slow, zick1982stokes},
\begin{align}\label{stokes_real}
\mu \nabla^2 \bm{v}(\bm{r})&=\nabla p(\bm{r}) + \sum_c
\bm{F}\left(\bm{r},\bm{r}_c, \bm{Q}\right), \\ \nonumber
\nabla \cdot \bm{v}(\bm{r})&=0,
\end{align}
where $\mu$ is the viscosity of the fluid where the spinners are immersed,
$\bm{v}(\bm{r})$ is the velocity field in the fluid and $p(\bm{r})$ is the pressure field in
the fluid. Since $\bm{F}$ is the force density that the fluid exerts on the spinners,
the force density that the spinners exert on the fluid is $-\bm{F}$, which explains the sign of $\bm{F}$
in eq. (\ref{stokes_real}). These are the forces drawn in Figure \ref{fig1}, and they make the fluid
around $\bm{r}_1$ rotate counterclockwise and the fluid around $\bm{r}_2$ rotate clockwise.
Both observables studied below, $B_\perp$ and $A_\perp$, are obtained from the fluid velocity field generated
by these point forces, the former from its local average and the latter from its variation across the spinners.
We have modeled the pair
of antiparallel spinners with the minimum amount of point forces required to
capture the essential physics. This is in line with our motivation
of developing a coarse grained description of these systems. However,
it is possible to include a distribution of forces around each
spinner. The shape of such distributions could be chosen, for example, to more
accurately represent the flow field near a spinner with a specific geometry
(\textit{e.g.} spherical). This would improve the description of the flow field near
the spinners but in the far-field our proposed model with four point forces
and a model with a finer distribution of forces should be equivalent
\cite{durlofsky1987dynamic,brady1988stokesian}.

Previous work has shown that
such self-driven antiparallel pairs of spinners self-organize onto crystalline
arrangements with orientational
order \cite{pingali2025orientational}. In what follows we assume that the crystalline arrangements
formed by the self-driven antiparallel pairs of spinners can be described as periodic lattices.
In a periodic lattice $\bm{r}_{c}=c_1 \bm{a}^{(1)}+c_2\bm{a}^{(2)}+c_3\bm{a}^{(3)}$
with $c_1, c_2, c_3 = 0, \pm 1, \pm 2, ...$, where $\bm{a}^{(1)}, \bm{a}^{(2)}, \bm{a}^{(3)}$
are the basis vectors determining the unit cell of the array. We study
the stability of the cluster to small perturbations around different periodic
arrangements. Given the assumption stated above the analysis presented
here applies only to large clusters of pairs of antiparallel spinners or to large crystalline
domains inside larger polycrystalline clusters.

To calculate the translational or swimming velocity of a pair of antiparallel spinners in the cluster
we employ the principle of conservation of linear momentum,
$m_c \bm{V}_{\rm cm}^{\rm S}+\rho V_{\rm f} (\bm{V}^{\rm f}+\bm{V}_{\rm cm}^{\rm S})=\bm{0}$.
Here, $\bm{V}^{\rm f}$ is the local volume-averaged fluid velocity
in the fixed-spheres frame of reference \cite{cordoba2023effects, cordoba2025stable},
$m_c$ is the total mass of the pair of spinners, $V_{\rm f}$ and
$\rho$ are the volume and density of the fluid contained in a reference sub-volume
$\mathcal{V}_{\rm f}$ centered on the pair (see below), respectively.
Then the swimming velocity of a pair of antiparallel spinners in the cluster
can be calculated as,
$\bm{V}_{\rm cm}^{\rm S}=-\rho V_{\rm f}/(m_c+\rho V_{\rm f})\bm{V}^{\rm f}$.
The volume-averaged fluid velocity can be obtained from,
\begin{align}\label{fluidv}
\bm{V}^{\rm f}=&\frac{1}{V_{\rm f}}\int_{\mathcal{V}_{\rm f}} \bm{v}(\bm{r}) d\bm{r}\\ \nonumber
=&-\frac{\zeta V^{\rm S}}{\pi^2 \mu V_{\rm f} V_0}
\sum_{\bm{k}\neq\bm{0}}\left[\frac{\bm{k} \bm{k}}{k^4}-\frac{\bm{\delta}}{k^2}\right]
\cdot \frac{\bm{Q}}{Q}
\\ \nonumber & \bigg[\sin\left( \frac{2 \pi \bm{k}\cdot R \bm{Q}\times\hat{\bm{n}}}{Q} \right)\bigg]
\left[\sin \left( \pi \bm{k}\cdot \bm{Q} \right) \right]
\int_{\mathcal{V}_{\rm f}} e^{-2\pi i (\bm{k}\cdot \bm{r})} d \bm{r}.
\end{align}
Equation (\ref{fluidv}) is a local volume-average approximation. If the integral were
taken over a whole unit cell, the integral of $e^{-2\pi i (\bm{k}\cdot \bm{r})}$ would vanish for every
$\bm{k}\neq\bm{0}$, and $\bm{V}^{\rm f}$ would reduce to the uniform ($\bm{k}=\bm{0}$) mode of the flow.
That mode is not determined by eq. (\ref{stokes_real}), because the net force exerted by each pair
on the fluid vanishes, and it only reflects the choice of the frame of reference. The average is
therefore taken over a reference sub-volume $\mathcal{V}_{\rm f}$ centered on the pair and smaller
than the unit cell, which retains the contribution of the $\bm{k}\neq\bm{0}$ modes, \textit{i.e.}
of the flow generated by the hydrodynamic interactions in the neighborhood of the pair.
The magnitude of $\bm{V}^{\rm f}$ depends on the choice of $\mathcal{V}_{\rm f}$. To compare the different
lattices on the same footing, we use the same $\mathcal{V}_{\rm f}$ for all of them, namely the ball of radius
$r_{\rm f}=\sqrt{2}h/4$ centered on the pair, which is the largest ball that does not overlap with the balls of
the nearest-neighbor pairs in any of the four lattices considered here.
The details on how starting from
eqs. (\ref{fconf}) and (\ref{stokes_real}) this expression for
$\bm{V}^{\rm f}$ is obtained are given in Section S1 of the
Supplementary Information (SI) file, together with the choice of $\mathcal{V}_{\rm f}$.

\begin{figure*}[h t]
\centering
\includegraphics[width=0.475\linewidth]{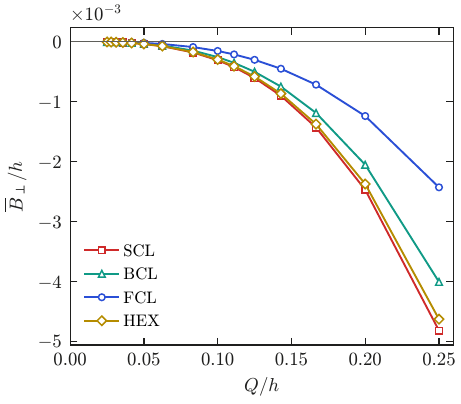}~~~~~
\includegraphics[width=0.425\linewidth]{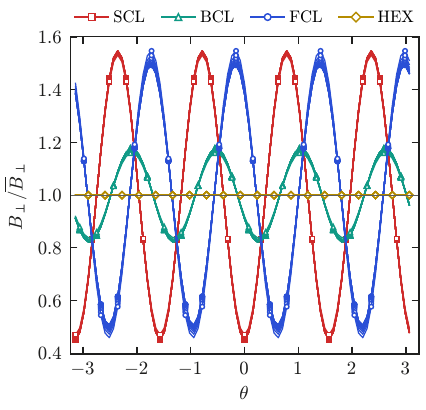}
\caption{Center of mass velocities for antiparallel pairs of spinners in
clusters with different 2D (\textit{i.e.} monolayer) crystalline arrangements. The left panel shows the
velocity averaged over different orientations with respect to one of the basis vectors
of the crystalline lattice. The right panel shows how the center
of mass velocity depends on the orientation with respect to one of the basis vectors
of the crystalline lattice, \textit{i.e.} $\bm{a}^{(1)}$.
The angle $\theta$ is positive when the pair of spinners
rotates in a counterclockwise direction and negative when clockwise.}
\label{fig3}
\end{figure*}

To study the stability of different types of crystalline arrangements onto which
the pairs of antiparallel spinners may self-organize we calculate
the hydrodynamic torques experienced
by the pairs of spinners in a crystalline cluster.
The effect of the velocity field
on the orientation of the pairs of spinners in the cluster is obtained by calculating
the net velocity that acts on the vector $\bm{Q}$,
\begin{align}\label{vconf}
\bm{V}_{\rm conf}^{\rm S}:=&\left[\bm{v}\left(\frac{\bm{Q}}{2}\mathbin{+}
 \frac{R}{Q}\bm{Q}\times\hat{\bm{n}}\right)-\bm{v}\left(\frac{\bm{Q}}{2}\mathbin{-}
 \frac{R}{Q}\bm{Q}\times\hat{\bm{n}}\right)\right] \\ \nonumber &-\left[\bm{v}\left(-
\frac{\bm{Q}}{2}\mathbin{+}\frac{R}{Q}\bm{Q}\times\hat{\bm{n}}\right)-
\bm{v}\left(-\frac{\bm{Q}}{2}\mathbin{-}\frac{R}{Q}\bm{Q}\times\hat{\bm{n}}\right)\right].
\end{align}
As it is shown in detail in Section S2 of the SI in a
periodic lattice this calculation is performed
using the solution of eq. (\ref{stokes_real}) in the Fourier space which gives,
\begin{align}\label{vconf_fourier}%
\bm{V}_{\rm conf}^{\rm S}=&\frac{4 \zeta V^{\rm S}}{\pi^2\mu V_0}
\sum_{\bm{k}\neq\bm{0}}\left[\frac{\bm{k} \bm{k}}{k^4}-\frac{\bm{\delta}}{k^2}\right]
\cdot \frac{\bm{Q}}{Q} \\ \nonumber
&\bigg[\sin\left( \frac{2 \pi \bm{k}\cdot R \bm{Q}\times\hat{\bm{n}}}{Q} \right)\bigg]^2
\left[ \sin \left( \pi \bm{k}\cdot \bm{Q} \right) \right]^2.
\end{align}
Here the velocity at the position of a point force excludes the singular Stokeslet of that same force.
In 3D lattices the sums are evaluated with the Ewald method and in monolayers with direct lattice sums
(see Section S2 of the SI).

For point forces in a perfect periodic lattice, the velocity field is symmetric
under inversion about the center of each pair, \textit{i.e.} $\bm{v}(-\bm{r})=\bm{v}(\bm{r})$ for
$\bm{r}_c=\bm{0}$. Hence $\bm{v}(\bm{r}_2)-\bm{v}(\bm{r}_1)=\bm{0}$, and $\bm{V}_{\rm conf}^{\rm S}$ does not
describe a rigid rotation of $\bm{Q}$. Instead, it measures the differential velocity of the fluid
across the diameter $2R$ of the spinners, \textit{i.e.} it probes the local shear and stretching of the
flow. Within our coarse-grained model, the component of $\bm{V}_{\rm conf}^{\rm S}$ perpendicular to $\bm{Q}$,
introduced in Section \ref{results_discussion}, is used as a measure of the orienting
hydrodynamic torque experienced by spinners of finite size $R$. The conversion of this local velocity
gradient into an effective rotation of $\bm{Q}$ requires ingredients beyond the present point-force
Stokes description, such as inertia or departures from a perfect lattice, which are present in the
detailed simulations of Refs. \cite{pingali2025orientational, yeo2015collective}.

In the next section the predictions obtained from eq. (\ref{fluidv}) for the
translational velocity of the spinners in the cluster are given and discussed.
Also, the stability of clusters with different lattice arrangements is analyzed
and discussed using the predictions obtained
from eq. (\ref{vconf_fourier}).

\section{Results and discussion}\label{results_discussion}

\begin{figure*}[h t]
\centering
\begin{overpic}[width=0.4\linewidth]{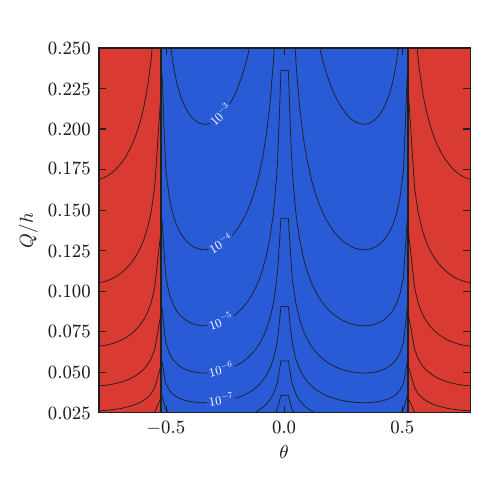}
\put(57,98){\bfseries\normalsize A}
\end{overpic}~~~
\begin{overpic}[width=0.4\linewidth]{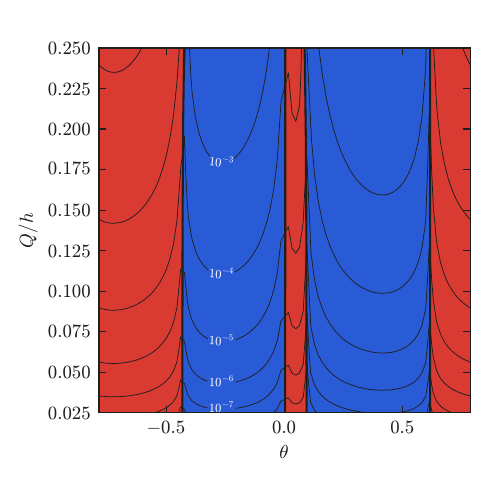}
\put(57,98){\bfseries\normalsize B}
\end{overpic} \\ \vspace{7mm}
\begin{overpic}[width=0.4\linewidth]{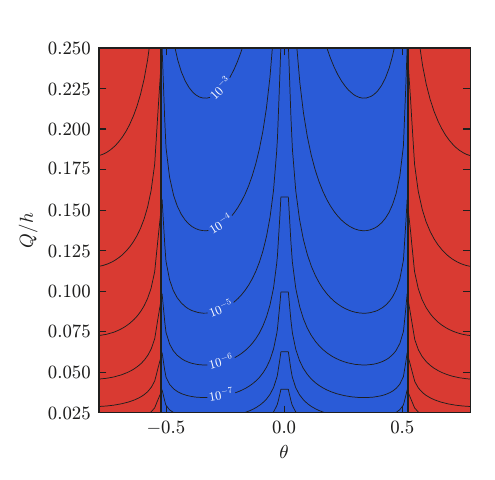}
\put(57,98){\bfseries\normalsize C}
\end{overpic}
\caption{Stability of 3D clusters of antiparallel pairs of spinners
with different crystalline arrangements: \textbf{A}) BCL,
\textbf{B}) FCL, \textbf{C}) Hexagonal.
Blue represents negative values of $A_\perp$ and red positive values of
$A_\perp$. The thick black line marks $A_\perp=0$ and the thin lines are contours of
$|A_\perp|/h$ (in units of $1/Q$) at the indicated powers of ten. A negative $A_\perp$ produces a torque that
will push $\bm{Q}$ towards its initial orientation, \textit{i.e.} $\bm{a}^{(1)}$,
stabilizing the crystalline structure of the cluster.
The angle $\theta$ is positive when the pair of spinners
rotates in a counterclockwise direction and negative when clockwise.
The magnitudes of the torques are shown in Figure S3 of the SI.}
\label{fig4}
\end{figure*}

The net swimming or translational velocity of an isolated pair of antiparallel spinners occurs
in the plane perpendicular to $\hat{\bm{n}}$ and in a direction perpendicular
to $\bm{Q}$. Therefore the swimming velocity that is calculated from
eq. (\ref{fluidv}) is characterized by its component in that direction,
$\displaystyle \left[\bm{V}^{\rm f}\right]_\perp:=
\frac{\zeta V^{\rm S}}{\mu}\frac{B_\perp}{h}
\frac{\bm{Q}}{Q} \times \hat{\bm{n}}$, where $h$ is the characteristic length
of the unit cell of the lattice (the edge of the cubic cell for the SCL, BCL and FCL, and both the in-plane distance between neighboring pairs and the distance between layers for the hexagonal lattice). A nonzero value
of this velocity indicates that a pair of spinners in the cluster indeed has a net
translational motion. The results for the
function $B_\perp/h$ calculated in several
2D and 3D lattice arrangements are shown in Figures \ref{fig2} and \ref{fig3}.
As examples we have considered here the simple cubic lattice (SCL),
the body-centered cubic lattice (BCL),
the face-centered cubic lattice (FCL) and the hexagonal lattice (HEX).
In those figures, the angle $\theta$ is the angle between $\bm{Q}$ and one of the basis vectors
of the crystalline lattice (see Figure \ref{fig1}).
In all the results presented here,
$\bm{Q}$ is initially aligned with $\bm{a}^{(1)}$
(or, for the BCL and FCL, with the projection of $\bm{a}^{(1)}$ onto the plane perpendicular to $\hat{\bm{n}}$)
and the pair of spinners rotates in a plane perpendicular to $\bm{a}^{(3)}$
(\textit{i.e.} $\bm{a}^{(3)}/a^{(3)}=\hat{\bm{n}}$) then the
angle between $\bm{Q}$ and $\bm{a}^{(1)}$ is
$\theta=\sin^{-1} \left(\left[\hat{\bm{a}}^{(1)}\times\frac{\bm{Q}}{Q} \right]
\cdot \hat{\bm{n}}\right)$, where $\hat{\bm{a}}^{(1)}$ is the unit vector along the projection of $\bm{a}^{(1)}$ onto the plane perpendicular to $\hat{\bm{n}}$, which equals $\bm{a}^{(1)}/a^{(1)}$ for the SCL and hexagonal lattices. The angle $\theta$ is positive when the pair of spinners
rotates in a counterclockwise direction and negative when clockwise.
For the calculations presented in the main text
we have made $R=0.5Q$ which is the maximum value that $R$ can take,
in other words this is the closest distance at which the two antiparallel spinners
in a pair can be. This scenario results in the maximum translational velocities for
a pair of antiparallel spinners. Results for the case when $R=0.25Q$
are shown in the SI, the overall trends are similar to the $R=0.5Q$ cases but the magnitude
of the translational velocities becomes smaller by a factor of about $0.5$, since $B_\perp$ is proportional to $R$. For $R=0.25Q$ the translational velocity in the hexagonal lattice and in the BCL also oscillates slightly with $\theta$, by up to $3\%$ and $6\%$, respectively, at $Q/h=0.25$.
We have considered both 2D and 3D lattice arrangements because the former are closer
to the monolayers that are more easily studied experimentally and
that have also been considered in previous theoretical work
\cite{pingali2025orientational}. Here a 2D arrangement, or monolayer, is a two-dimensional
periodic lattice of pairs of spinners immersed in an unbounded three-dimensional Stokes fluid, not a
purely two-dimensional fluid. For the BCL and FCL the plane of the monolayer, spanned by $\bm{a}^{(1)}$
and $\bm{a}^{(2)}$, is not perpendicular to $\hat{\bm{n}}$. Center of mass velocities for antiparallel pairs of spinners in
clusters with the four different 3D crystalline arrangements are shown in Figure \ref{fig2}.
In general the magnitude of the translational velocity increases with increasing
volume fraction (\textit{i.e.} increasing $Q/h$ ratio) of pairs of spinners in the cluster.
The magnitude of the translational velocity also depends on the angle $\theta$, except in the hexagonal lattice and in the BCL, as explained below.
The translational velocity oscillates between a minimum value and a maximum value
but the angle $\theta$ where each of the extrema is located depends on the type of lattice.
Recall that the angle $\theta$ represents rotations of the vector $\bm{Q}$ in the
plane perpendicular to $\hat{\bm{n}}$. To construct the figures in this paper $\hat{\bm{n}}$
has been chosen to be aligned with the basis vector $\bm{a}^{(3)}$ of each
crystalline lattice. When $\theta=0$
the vector $\bm{Q}$ is perfectly aligned with the basis vector $\bm{a}^{(1)}$
of the crystalline lattice. The dependence on $\theta$ of the translational
velocity shown in Figure \ref{fig2} arises from each particular lattice symmetry
in the plane perpendicular to $\bm{a}^{(3)}$. For the SCL and hexagonal lattice
the vectors $\bm{a}^{(1)}$ and $\bm{a}^{(2)}$ are perpendicular to $\bm{a}^{(3)}$,
but for the BCL and FCL they are not. In the SCL and FCL the translational velocity oscillates with period $\pi/2$, while in the hexagonal lattice and in the BCL it does not depend on $\theta$ for $R=0.5Q$, because $\bm{a}^{(3)}$ is a six-fold axis of the former and a three-fold axis of the latter (a body diagonal of the cube).
However we will show below that the lattice arrangements are only stable for certain
values of the angle $\theta$ and therefore, in practice, only certain translational velocities
can actually be observed for each lattice arrangement.
In the case of the 3D lattices the clusters with the SCL arrangement
exhibit the largest translational velocities,
followed closely by clusters with the hexagonal lattice
arrangement, and then by the BCL. Clusters with the FCL arrangement show significantly smaller
translational velocities than clusters with the other lattice arrangements, about three times smaller than in the SCL and hexagonal arrangements.
The translational velocities of clusters with the 2D
lattice arrangements are shown in Figure \ref{fig3}. In these monolayers the translational velocity
of the pair of antiparallel spinners in the cluster also increases
with increasing volume fraction of pairs of spinners in the cluster. In the SCL and hexagonal arrangements the translational velocities of the monolayers are slightly smaller than in 3D (by about $5\%$), while in the BCL and FCL arrangements they are larger (by about $10\%$ and $60\%$, respectively).
In clusters with the 2D lattice arrangements the SCL and the hexagonal lattice
exhibit almost identical translational velocities. Clusters
with the BCL and FCL arrangements exhibit translational velocities smaller than the velocities observed in the SCL and hexagonal lattice
arrangements, by about $15\%$ and $50\%$, respectively. In these monolayers the translational velocity of clusters in the hexagonal arrangement does not depend on $\theta$ (its variations are smaller than $10^{-5}$ in relative terms), while in the SCL, BCL and FCL arrangements it oscillates with $\theta$.

\begin{figure*}[h t]
\centering
\begin{overpic}[width=0.4\linewidth]{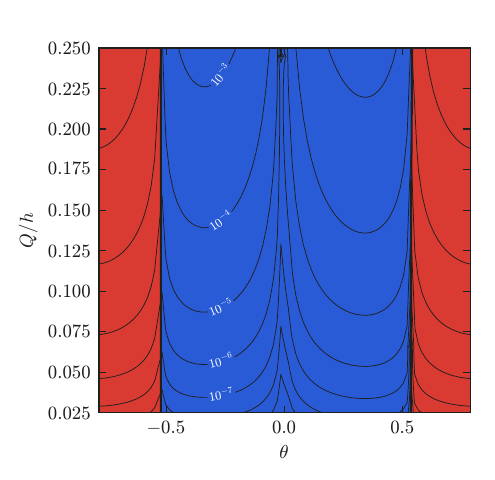}
\put(57,98){\bfseries\normalsize A}
\end{overpic}~~~
\begin{overpic}[width=0.4\linewidth]{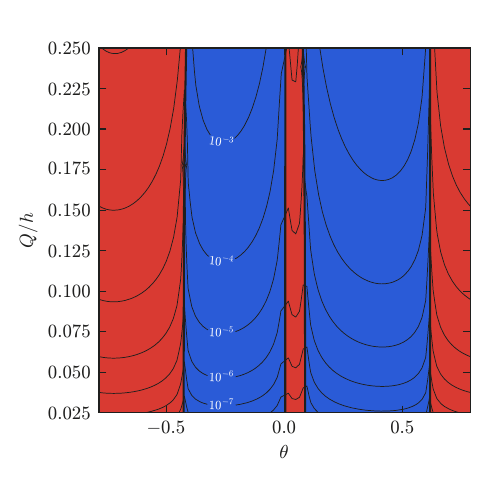}
\put(57,98){\bfseries\normalsize B}
\end{overpic} \\ \vspace{7mm}
\begin{overpic}[width=0.4\linewidth]{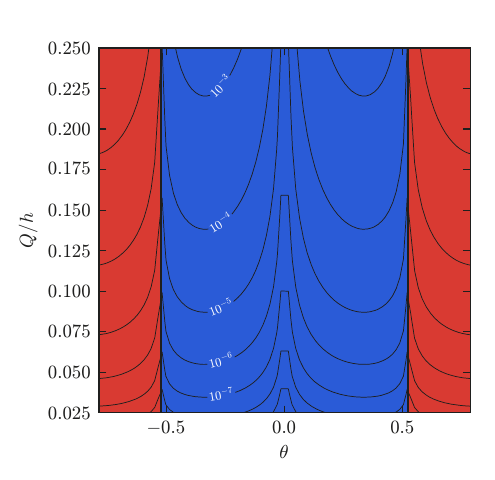}
\put(57,98){\bfseries\normalsize C}
\end{overpic}
\caption{Stability of 2D (\textit{i.e.} monolayer) clusters of antiparallel pairs of spinners
with different crystalline arrangements: \textbf{A}) BCL,
\textbf{B}) FCL, \textbf{C}) Hexagonal.
Blue represents negative values of $A_\perp$ and red positive values of
$A_\perp$. The thick black line marks $A_\perp=0$ and the thin lines are contours of
$|A_\perp|/h$ (in units of $1/Q$) at the indicated powers of ten. A negative $A_\perp$ produces a torque that
will push $\bm{Q}$ towards its initial orientation, \textit{i.e.} $\bm{a}^{(1)}$,
stabilizing the crystalline structure of the cluster.
The angle $\theta$ is positive when the pair of spinners
rotates in a counterclockwise direction and negative when clockwise.
The magnitudes of the torques are shown in Figure S3 of the SI.}
\label{fig5}
\end{figure*}

In a cluster of pairs of antiparallel spinners the net rate of change in the
direction of $\bm{Q}$ that is calculated from eq. (\ref{vconf}) can be decomposed
into a component parallel to $\bm{Q}$ and a component perpendicular to $\bm{Q}$.
The component of the velocity that is perpendicular to $\bm{Q}$ and can therefore
change the orientation of $\bm{Q}$ is the one that can stabilize or
destabilize a particular crystalline arrangement of the cluster.
Moreover we are interested in rotations that occur in the same plane in which
each individual spinner is rotating.
Therefore the component of $\bm{V}_{\rm conf}^{\rm S}$ that
provides the desired information can be expressed as,
$\left[\bm{V}^{\rm S}_{\rm conf}\right]_\perp:=\left[\bm{V}^{\rm S}_{\rm conf}\cdot\left(\frac{\bm{Q}}{Q} \times \hat{\bm{n}}\right)\right]\frac{\bm{Q}}{Q} \times \hat{\bm{n}}$,
and its effect on the orientation of $\bm{Q}$ is quantified by the dimensionless coefficient
$A_\perp=\frac{\mu h}{\zeta V^{\rm S}}\left(\frac{\bm{Q}}{Q} \times \bm{V}^{\rm S}_{\rm conf}\right)
\cdot \left(\hat{\bm{a}}^{(1)}\times\frac{\bm{Q}}{Q}\right)$
with $\bm{V}^{\rm S}_{\rm conf}$ calculated using eq. (\ref{vconf_fourier}).
The results for the functions $A_\perp$ calculated in several
2D and 3D crystalline lattices are shown in Figures \ref{fig4} and \ref{fig5} below.
Again, the angle $\theta$ is the angle between $\bm{Q}$ and one of the basis vectors
of the crystalline lattice, as it was defined in more detail above.
Recall that the angle $\theta$ is positive when the pair of spinners
rotates in a counterclockwise direction and negative when it rotates in a clockwise direction.
Since $\hat{\bm{a}}^{(1)}\times\frac{\bm{Q}}{Q}=\sin\theta\,\hat{\bm{n}}$, this definition
gives $A_\perp=\frac{\mu h}{\zeta V^{\rm S}}\sin\theta\left(\frac{\bm{Q}}{Q}\times\bm{V}^{\rm S}_{\rm conf}\right)\cdot\hat{\bm{n}}$,
where $\left(\frac{\bm{Q}}{Q}\times\bm{V}^{\rm S}_{\rm conf}\right)\cdot\hat{\bm{n}}/Q$ is the rate of rotation of $\bm{Q}$
about $\hat{\bm{n}}$ implied by $\bm{V}_{\rm conf}^{\rm S}$, positive in the counterclockwise direction.
Therefore $A_\perp<0$ when this rotation has the opposite sense to $\theta$.
Given the way that $\bm{V}_{\rm conf}^{\rm S}$ has been defined in eq. (\ref{vconf}),
positive values of $A_\perp$ will push $\bm{Q}$ away from its initial orientation destabilizing
the cluster.
But negative values of $A_\perp$ will push $\bm{Q}$ towards its initial orientation
stabilizing the crystalline structure of the cluster.
Figure \ref{fig1} shows a diagram of a pair of rotating spinners
where the direction of the fluid velocities induced by hydrodynamic interactions
are shown for a case where the
interactions will push $\bm{Q}$ towards its initial orientation, stabilizing the cluster.
Note that in the way that $\bm{V}_{\rm conf}^{\rm S}$ has been
defined in eq. (\ref{vconf}) the scalar
$A_\perp=-\frac{\mu h}{\zeta V^{\rm S}}\sin\theta\left[(\hat{A}_\perp-\hat{B}_\perp)-(\hat{C}_\perp-\hat{D}_\perp)\right]$,
where $\hat{A}_\perp$, $\hat{B}_\perp$, $\hat{C}_\perp$ and $\hat{D}_\perp$ are the components along
$\frac{\bm{Q}}{Q}\times\hat{\bm{n}}$ of the fluid velocity at the four point forces of the pair,
labeled as in Figure \ref{fig1}, will always be negative if the velocities
induced by the hydrodynamic interactions tend to stabilize the cluster.

Figures \ref{fig4} and \ref{fig5} show stability
maps for clusters arranged in
three of
the four different lattices considered here.
The maps show for which values of volume fraction of pairs of spinners in the cluster and for which
$\theta$ angles each of the lattice arrangements is stable.
In the figures, the color blue represents stable conformations
(\textit{i.e.} negative values of $A_\perp$) and red
represents unstable conformations (\textit{i.e.} positive values of
$A_\perp$). A negative $A_\perp$ produces a torque that
will push $\bm{Q}$ towards its initial orientation, \textit{i.e.} $\bm{a}^{(1)}$,
stabilizing the crystalline structure of the cluster. The stability maps
for the 3D lattices are shown in Figure \ref{fig4}.

Clusters with the SCL arrangement
are neutrally stable (\textit{i.e.} critically stable): they do not experience
any orienting hydrodynamic torque, so a perturbation of $\theta$ is neither amplified nor
corrected. As discussed below, in this arrangement $A_\perp$ vanishes identically by symmetry.
Clusters
with the FCL lattice arrangement
show a stable region for clockwise rotations of the pair of spinners
(\textit{i.e.}, in Figure \ref{fig4}B, the blue region for negative
values of $\theta$, down to $\theta\approx-0.43$~rad) but can become
unstable for small counterclockwise rotations with respect to the basis vector of the lattice, $\bm{a}^{(1)}$
(\textit{i.e.}, in Figure \ref{fig4}B, the red region for positive
values of $\theta$, $0<\theta<0.09$~rad). Hence, in the FCL arrangement $\bm{a}^{(1)}$ is not an equilibrium orientation. The orienting torque vanishes at $\theta^*\approx0.09$~rad, where $A_\perp$ changes from positive to negative values, and the pairs rotate towards this orientation from any $\theta$ between $-0.43$ and $0.62$~rad.
Clusters with the BCL and hexagonal lattice arrangements exhibit stable regions for
both clockwise and counterclockwise rotations with respect to $\bm{a}^{(1)}$.
The width of the stable region with respect to $\theta$ is $\pi/3\approx1.05$
rad, bounded by $\theta=\pm\pi/6$ for every $Q/h$, for
both the BCL and the hexagonal lattice arrangements. Moreover, the magnitude of the
stabilizing torques increases with increasing volume fraction of spinners
(\textit{i.e.}, larger $Q/h$ ratio) in the cluster. In view of the stability of each arrangement
one can re\"{e}xamine the translational
velocity of the center of mass of the pair of spinners in the cluster. Noting the
results of Figure \ref{fig2} one sees that only in
clusters arranged in the BCL or hexagonal lattice
can the antiparallel pairs of spinners achieve their maximum translational velocity, since in these two arrangements the translational velocity does not depend on $\theta$.
Note that, although clusters with the SCL arrangement exhibit the largest translational
velocities, they are only neutrally stable. Hence their orientation, and therefore
their translational velocity, is not selected by the hydrodynamic interactions.

The stability maps
for clusters in the 2D lattice arrangements are shown in Figure \ref{fig5}. For these monolayers the
clusters with a SCL arrangement are also neutrally stable, since they have no orienting hydrodynamic
torque, for all volume fractions. As in the case of 3D lattice arrangements,
clusters with the FCL arrangement
show a stability region for clockwise rotations of the pair of spinners but can become
unstable for small counterclockwise rotations with respect to $\bm{a}^{(1)}$, and the pairs rotate towards $\theta^*\approx0.08$~rad.
Clusters with the BCL and hexagonal lattice arrangements also exhibit a stable region.
The stable region of clusters with the BCL arrangement has nearly the same width as in the 3D case, except at $Q/h=0.25$, where a narrow unstable band appears next to $\theta=0$ on the clockwise side. The hexagonal lattice
arrangement still exhibits a stable region with a width of $\pi/3\approx1.05$ rad with respect
to $\theta$. In view of these stability diagrams for the clusters with the 2D lattice
arrangements one can go back to the translational velocities that were
previously calculated for the clusters with these lattice arrangements. Re\"examining
Figure \ref{fig3} shows that monolayer clusters with hexagonal lattice arrangement
can achieve their maximum translational velocities. In 2D, clusters with the BCL arrangement reach, within their stable region, between about $0.7$ and $1$ times the velocity of the hexagonal arrangement, depending on $\theta$, and between $0.73$ and $0.80$ times at $Q/h=0.25$.

\begin{figure}[ht]
\centering
\includegraphics[width=0.8\linewidth]{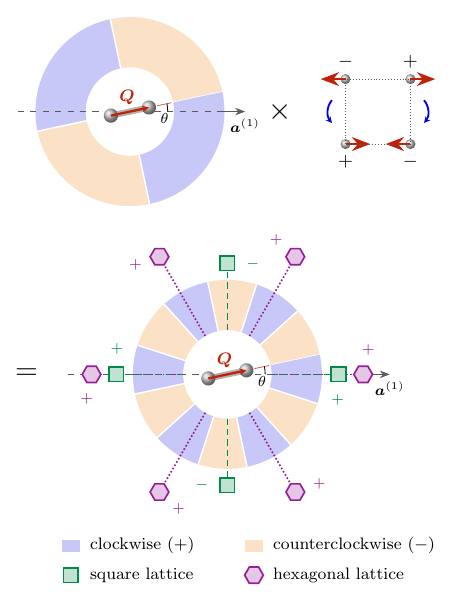}
\caption{Angular dependence of the torque exerted by one neighboring pair.
The lateral flow of a point force (four regions, top left)
combined with the four alternating point forces of a pair (top right, \textit{i.e.} the forces $-\bm{F}$ exerted on the fluid,
as in Figure \ref{fig1}) gives a torque
with twelve regions of $30^\circ$ (bottom).
Colors indicate the sense in which a neighbor located in that region rotates $\bm{Q}$.
Square-lattice neighbors fall on regions of alternating sign and cancel, while
hexagonal-lattice neighbors fall on regions of the same sign and add up.
The angle $\theta$ is exaggerated for clarity.}
\label{fig_harmonics}
\end{figure}

The absence of an orienting torque in the SCL arrangement and its
reinforcement in the hexagonal arrangement can be understood from symmetry.
A pair of antiparallel spinners exerts four point forces with alternating signs,
eq. (\ref{fconf}), and $\bm{V}_{\rm conf}^{\rm S}$ combines the fluid velocity at
the same four points with alternating signs, eq. (\ref{vconf}).
As a result, the torque that a single neighboring pair exerts on a given pair depends
on the angle $\alpha$ between $\bm{Q}$ and the position of the neighbor
approximately as $\sin 6\alpha$, \textit{i.e.} a pattern of twelve regions of $30^\circ$
with alternating signs that rotates with $\bm{Q}$, see Figure \ref{fig_harmonics}.
In a square lattice (and in each layer of the SCL arrangement perpendicular to $\hat{\bm{n}}$) consecutive neighbors are $90^\circ$ apart, \textit{i.e.} three regions,
so they always fall on regions of opposite sign and, for $R=0.5Q$, their contributions
cancel exactly for any $\theta$. Hence the SCL arrangement has no orienting
hydrodynamic torque, \textit{i.e.} it is neutrally (critically) stable. This is clearly seen in
Figure S3 of the SI, where the magnitude of $A_\perp$ for the SCL arrangement
is between 7 and 14 orders of magnitude smaller than for the other arrangements,
\textit{i.e.} at the level of the round-off error of double-precision arithmetic.

It should be noted that this neutral (critical) stability is a property of the
deterministic analysis presented here. If Brownian forces were included, the orientation of the
pairs in a SCL arrangement would perform a random walk, since no hydrodynamic torque pushes
$\bm{Q}$ back towards $\bm{a}^{(1)}$, and its mean-squared angular displacement would grow
linearly in time. Therefore, in a dynamic regime with thermal fluctuations, the SCL arrangement
should be regarded as unstable rather than neutrally stable.

In a hexagonal lattice consecutive neighbors are
$60^\circ$ apart, \textit{i.e.} two regions, so they always fall on regions of the same sign
and their contributions add up, giving a net torque that varies as $\sin 6\theta$.
With the sign conventions of eqs. (\ref{fconf}), (\ref{stokes_real}) and (\ref{vconf}), this torque
pushes $\bm{Q}$ back towards $\bm{a}^{(1)}$ for $0<|\theta|<\pi/6$, so that $A_\perp<0$ in that interval.
This torque vanishes at $\theta=0$ and at $\theta=\pm\pi/6$, which are exactly the edges of the stable region of the hexagonal arrangement, of width $\pi/3$. The same holds for the BCL, since, seen along $\bm{a}^{(3)}$, a body diagonal of the cube, it has a three-fold axis. This explains why the 3D BCL and hexagonal arrangements share the same stable region in Figure \ref{fig4}.
The proof of the exact cancellation in the SCL arrangement and of the six-fold
dependence in the hexagonal arrangement and in the BCL is given in Section S3 of the SI.

\begin{figure}[ht]
\centering
\includegraphics[width=\linewidth]{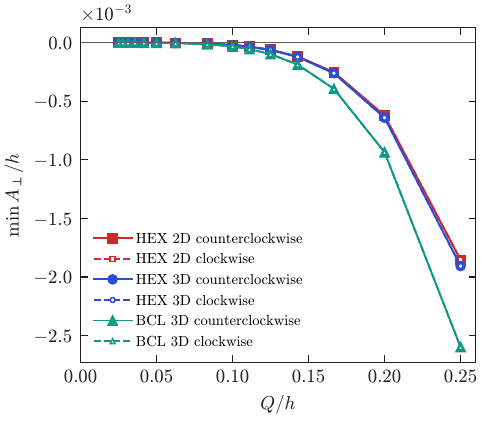}
\caption{Values of the minima of $A_\perp$ for the stable clusters of antiparallel
pairs of spinners.
Deeper minima in $A_\perp$ indicate larger stabilizing torques.
The counterclockwise label refers to positive values of $\theta$,
while the clockwise label refers to negative values of $\theta$
in Figures \ref{fig4} and \ref{fig5}.}
\label{fig6}
\end{figure}

Figure \ref{fig6} shows the value of the hydrodynamic torques at the values of $Q/h$ and $\theta$
where the clusters with BCL and hexagonal lattice arrangements are the most stable for both
clockwise and counterclockwise rotations.
It can be observed that the stabilizing hydrodynamic torques of clusters with the hexagonal lattice arrangement are almost the same in 3D and 2D, and that clusters with the 3D BCL arrangement have stabilizing torques between about $1.4$ and $1.6$ times larger. This indicates that, in 3D, clusters with the BCL arrangement resist perturbations more strongly, while clusters with the hexagonal arrangement are stable over the same range of orientations and produce larger translational velocities.
Again, for the calculations presented in the main text
we have made $R=0.5Q$ which is the maximum value that $R$ can take,
in other words, this is the closest distance at which the two antiparallel spinners
in a pair can be. This scenario results in the maximum hydrodynamic torques for
a pair of antiparallel spinners. Results for the case when $R=0.25Q$
are shown in the SI, the overall trends are similar to the $R=0.5Q$ cases but the magnitude
of the hydrodynamic torques becomes smaller by a factor of about $0.25$, since $A_\perp$ is proportional to $R^2$.

In previous work monolayers
of antiparallel spinners were studied using molecular dynamics
with fully resolved hydrodynamics, including inertia, using the smoothed profile
method \citep{pingali2025orientational}.
That work showed that spinner pairs with antiparallel axes of rotation
form stable translating
pairs, similar to those observed in the Stokes regime as they
are stabilized by the attractive accelerated flow that develops between them.
It was also observed in that work
that at low packing fractions the spinners predominantly
align their rotational axes in the direction perpendicular to the monolayer plane
and they exhibit a disordered state, continuously forming and breaking translating pairs.
As the area packing fraction increases above $\sim0.7$, the
monolayer of antiparallel spinner pairs undergoes two notable
transitions. First, long-range spatial order emerges in the form
of a two-dimensional hexagonal crystal. Second, this spatial arrangement
induces a geometric frustration in the antialignment of
neighboring spinners, which they resolve by reorienting their
rotation axes parallel to the monolayer plane.

Previous works had also studied monolayers of spinners
using multi-particle simulations that resolve hydrodynamics in the Stokes regime
\cite{yeo2015collective, matsunaga2020diffusion}.
But \citet{matsunaga2020diffusion} did not
study mixtures of antiparallel spinners so it is less relevant to the present work.
\citet{yeo2015collective} studied mixtures of
antiparallel spinners, and similarly to \citet{pingali2025orientational}
also focused on monolayers only.
Ref. \cite{yeo2015collective} utilizes the force-coupling method
to calculate the hydrodynamic interactions
between spinners. The long-range multi-body interactions were resolved by solving the
Stokes equations with regularized low-order multi-poles. Their
simulations also include the short-range lubrication interactions between spinners.
At spinner densities between about $0.4$ and $0.6$ they observe
superdiffusive behavior in the mean-squared
displacement of the individual spinners. Moreover they also observe that
the flow produced by the spinners induces clustering
of antiparallel spinners, and above a critical spinner density, dynamic hexagonal crystals form.
The main difference between the methods of Ref. \cite{yeo2015collective} and
Ref. \cite{pingali2025orientational} is that the latter includes the fluid inertia while
the former does not. But both works have very similar findings.
The results obtained here in the Stokes regime and with a more coarse-grained
description also show that
hydrodynamic interactions between pairs of antiparallel
spinners produce a net translating motion. Moreover we have also shown
that these pairs of spinners have a tendency to form stable hexagonal arrangements,
and our symmetry analysis shows that this preference is already encoded in the angular
structure of the Stokes flow generated by a single pair of antiparallel spinners.
Both results are in good qualitative agreement with the findings
of Ref. \cite{yeo2015collective} and Ref. \cite{pingali2025orientational}.

\section{Conclusions}

The results presented here indicate that the hexagonal arrangements
formed by pairs of antiparallel spinners are not only
stable as monolayers but can also form in 3D. Additionally we have shown that
in 3D the pairs of antiparallel spinners can also form
stable body-centered cubic arrangements. Both arrangements are stable over the same range of orientations, $|\theta|<\pi/6$, and the stabilizing hydrodynamic torques are larger in the body-centered cubic arrangement.
From the stable crystalline arrangements the one
that produces the hydrodynamic interactions that induces the largest translating velocities
is the 3D hexagonal lattice.
A symmetry argument explains these results. The torque that a neighboring
pair exerts on a given pair has a six-fold angular dependence, so it cancels exactly in
the SCL arrangement when the two spinners of each pair are in contact, which is therefore neutrally stable, and is reinforced in the
hexagonal arrangement (see Section S3 of the SI).

The mean-field approach used here to calculate the
hydrodynamic interactions between the pairs of
antiparallel spinners has some limitations.
For instance, one can only study the stability of a particular
homogeneous crystalline arrangement. It is not possible with the approach used here
to study the dynamics of how a particular arrangement is formed or what happens
if it becomes unstable due, for example, to inertial forces.
Previous work has shown that in monolayers
after this homogeneous crystalline state is reached, the pairs of spinners realigned their axes
with the monolayer plane. After this realignment
a steady state is reached where islands of hexagonal crystals
separated by grain boundaries coexist \citep{pingali2025orientational}.
This polycrystalline steady state is characterized by a low translational velocity
\citep{pingali2025orientational}. The modeling approach used here
does not allow one to study the transition of the cluster of antiparallel spinners
to this polycrystalline state.
However, the mean-field approach presented here provides a coarse-grained tool to identify possible
crystalline arrangements that clusters of spinners may form.
Some of those configurations may be hard to observe in more detailed simulations if
one does not have an indication of the conditions under which they may occur. The method
presented here can provide a fair initial estimate of those conditions.
Moreover, as typical with coarse graining the approach
used here can also help to identify what elements are key in the observations
providing additional insight into the phenomenon.

\section*{Supplementary Material}
\noindent Details of the derivations of the
model equations, choice of the reference sub-volume used to compute $\bm{V}^{\rm f}$, numerical evaluation of the lattice sums, proof of the cancellation of the hydrodynamic
torques in the SCL arrangement and of their reinforcement in the hexagonal arrangement
(Section S3), magnitudes of $A_\perp$ in each lattice, and figures with results for other values of the
model parameters.

\section*{Conflicts of interest}

\noindent There are no conflicts to declare.

\section*{Data Availability Statement}
\noindent The data that supports the findings of this study are available
within the article and its supplementary material. The code used to compute all the results, the data shown in the figures and the convergence tests of the lattice sums are openly available at \url{https://github.com/th-martinod/swimmers-ewald}.

\section*{Acknowledgements}
\noindent We acknowledge
computational resources
provided by EAFIT's University Apolo Research Computing
Center.

\section*{References}

\bibliography{referencesswimmer}%

\end{document}